\documentclass[12pt,a4paper]{article}
\pdfoutput=1

\usepackage{amssymb}
\usepackage{amsmath}
\usepackage{amsfonts}
\usepackage{amsthm}
\usepackage{mathrsfs}
\usepackage{booktabs} 
\usepackage{amsmath} 
\usepackage{tabularx}  
\usepackage{enumitem}
\usepackage{setspace}
\usepackage{color}
\usepackage[pdftex]{graphicx}
\usepackage{authblk}
\usepackage{subfigure}
\usepackage{float}
\usepackage[utf8]{inputenc}
\usepackage{subfigure}  			
\usepackage{adjustbox}
\usepackage[font=small]{caption}	
\usepackage[compress]{cite}         
\usepackage{float}
\usepackage{url}

\usepackage{datetime}

\usepackage{pgfplots}   			
	\pgfplotsset{width=10cm}
	\usepackage{bbm}
	\usepackage{tensor}
	\usepackage{slashed}

\numberwithin{equation}{section}

\theoremstyle{plain}

\newtheorem{remark}{Remark}

\title{From Dynamical Casimir Effect to Analogue Hawking Radiation in a Superconducting Circuit}
\author{Vladimir Toussaint\thanks{{\tt vladimir.toussaint@nottingham.edu.cn}} }
\affil{School of Mathematical Sciences,\\ 
University of Nottingham Ningbo China,\\
Ningbo 315100, PR China}

\date{\today}

\begin{document}

\maketitle
\begin{abstract}
We show that a superconducting coplanar waveguide (CPW) terminated by a
flux-tunable SQUID --- the same platform used in dynamical Casimir
experiments --- can realise analogue Hawking radiation when driven
with a monotonic Fermi--Dirac velocity ramp
$\dot L(t) = v_f/(1+e^{-t/\tau_s})$, with $\tau_s$ the characteristic
timescale of the velocity switch-on and $v_f$ the final velocity. We
derive the exact Bogoliubov transformation for all three kinematic
regimes --- subluminal ($\alpha\equiv v_f/v<1$), luminal ($\alpha=1$),
and superluminal ($\alpha>1$), where $v$ is the CPW phase velocity. In
the subluminal regime no horizon exists; the output is a two-mode
squeezed state with an infrared-finite spectrum and exponential
high-frequency suppression, analogous to dynamical Casimir emission
but driven by a single ramp rather than periodic modulation. For
$\alpha>1$ a local horizon forms with a square-root singularity; the same Bogoliubov coefficient  develops a resonant pole at $\omega=\omega'$ with
a coefficient independent of $\alpha$, and away from resonance the
spectrum exhibits non-thermal power-law tails. Both the subluminal
and superluminal branches converge smoothly to the same luminal fixed
point as $\alpha\to1^\mp$. In the luminal near-horizon limit, the
kernel reduces to the universal Carlitz--Willey form
$|\beta_{\omega\omega'}^{(0)}|^2 =
\frac{1}{2\pi\kappa\,\omega'}\frac{1}{e^{2\pi\omega/\kappa}-1}$
with surface gravity $\kappa=1/(2\tau_s)$, confirming that
dynamical Casimir emission and analogue Hawking radiation are
trajectory limits of a single moving-boundary theory. For
experimentally accessible parameters
($L_{\min}=1.2\,\mathrm{mm}$, $\tau_s=20\,\mathrm{ps}$) in the luminal regime,
the Hawking temperature reaches $T_H\approx 30\,\mathrm{mK}$. We show
that two complementary signatures --- a thermal power spectral
density and a cross-correlation decaying as $1/\omega'$ --- are
measurable with current microwave technology, and discuss practical
constraints from SQUID flux range and the validity of the Dirichlet
approximation.
\end{abstract}

\section{Introduction}
\label{sec:intro}

We study analogue Hawking radiation from a single SQUID-terminated coplanar waveguide driven by a monotonic velocity ramp — one of two approaches to analogue gravity in superconducting circuits.
The first makes the propagation speed of the transmission line space- and
time-dependent, following the fluid analogy of Unruh \cite{Unruh1981}.
This is realised with dc-SQUID arrays, where a flux bias propagating
along the transmission line lowers the local phase velocity, creating a horizon where
this velocity matches the speed of the flux front
\cite{Nation2009,BlencoweWang2020}. The emitted temperature is set by
the velocity gradient at the horizon. This approach is reasonably mature theoretically and, with Josephson traveling-wave parametric amplifiers, approaching experimental realisation \cite{BlencoweWang2020}.
Analogous schemes were  explored in optical waveguides (the
first such proposal \cite{SchutzholdUnruh2005}), fibres
\cite{Philbin2008}, and Bose-Einstein condensates
\cite{Garay:1999sk, Garay:2000jj, Novello:2002qg,Steinhauer2019}.

The second approach is the moving‑boundary analogy, where the medium's phase velocity is kept uniform, and an effective horizon is generated solely by the relativistic motion of a physical boundary. This is the moving mirror model in \(1+1\) dimensions, connected to black hole evaporation\cite{Davies:1977yv,CarlitzWilley1987}. An eternally accelerating mirror produces a thermal Planck flux, while finite‑time ramps give nearly thermal spectra with a calculable infrared cutoff \cite{Good2020}. In superconductors, the dominant boundary realisation has been the
dynamical Casimir effect (DCE). First predicted by Moore in 1970~\cite{Moore1970},
it describes photon creation from the quantum vacuum by a non-adiabatically
moving boundary. This was experimentally realized in a coplanar waveguide
terminated by a flux-tunable SQUID, which imposes a Robin-type boundary
condition whose effective length ($L_\text{eff}\equiv L(t)$) is set by the Josephson inductance; in the
long-wavelength limit $kL_\text{eff}\ll 1$ this reduces to an effective Dirichlet
mirror at a flux-dependent position, so that  modulating the flux shifts the
boundary without moving matter
\cite{Wilson2011,Johansson2009,johansson_2010}. Wilson et al.\cite{Wilson2011} used a periodic, near-relativistic SQUID oscillation and observed two‑mode squeezing consistent with vacuum pair creation; similar emission from a Josephson metamaterial was reported by L\"ahteenm\"aki et al.\ \cite{Lahteenmaki2013}. Because the operating point is periodic and horizonless, those experiments produce no analogue Hawking radiation. Analogous moving-boundary schemes have been pursued in other platforms: laser-driven flying plasma mirrors \cite{Chen:2015bcg,AnaBHEL:2022sri}, optically modulated cavities \cite{Faccio:2011nwa}, dispersion-oscillating fibres that realise an optical DCE \cite{Vezzoli2019}, and ultrashort laser filaments argued to show Hawking-like emission \cite{Belgiorno:2010wn} (though this interpretation was challenged \cite{Schutzhold:2010am}).

Single-boundary Hawking with a SQUID termination has received much less attention than the array work. Most SQUID Hawking proposals rely on a spatially varying line \cite{Nation2009,BlencoweWang2020}. Among proposals that keep a single coplanar waveguide and invoke the moving-mirror picture, two routes exist: Johansson et al.\ treat a single SQUID as one effective mirror under a weak periodic drive, realising the DCE in an open line or a single-sided resonator \cite{johansson_2010}; Garc\'ia Mart\'in-Caro et al.\ instead place SQUIDs at both ends to form a finite cavity and study bouncing, finite-time trajectories \cite{GarciaMartinCaro2023}. In the two-mirror cavity case, standing-wave transients and greybody oscillations (the finite-acceleration corrections to the thermal spectrum) mask the clean single-mirror Carlitz--Willey limit. A single SQUID driven by a monotonic ramp to the luminal condition $|\dot L|\to v$, with an exact Bogoliubov kernel and a controlled near-horizon reduction to the Carlitz--Willey form \cite{CarlitzWilley1987}, has not been treated as a concrete experimental proposal.

We address this gap here by using the same hardware as the dynamical Casimir experiments --- a SQUID-terminated coplanar waveguide --- but drive it with a Fermi--Dirac velocity ramp $\dot L(t)=v_f/(1+e^{-t/\tau_s})$ instead of a periodic oscillation. We consider subluminal ($\alpha=v_f/v<1$), luminal ($\alpha=1$), and superluminal ($\alpha>1$) regimes. All three are described by a single exact Bogoliubov coefficient \(\beta_{\omega\omega'}\) that depends continuously on \(\alpha\) (taking Gamma-, Beta-, and hypergeometric form in the three regimes). In the subluminal regime ($\alpha<1$), no horizon forms; the output is a two-mode squeezed state with exponential high-frequency suppression $e^{-2\pi\tau_s(1-\alpha)\omega'}$ and infrared-finite behaviour $|\beta|^2\propto\omega'$. As $\alpha\to1^-$, this reduces smoothly to the luminal Beta function.  In the luminal near‑horizon limit, with retarded time $|u|\ll\tau_s$ and $2\tau_s\ln(\tau_s/|u|)\gg|u|$, the kernel reduces to the Carlitz–Willey form $|\beta_{\omega\omega'}^{(0)}|^2 =
\frac{1}{2\pi\kappa\,\omega'}\frac{1}{e^{2\pi\omega/\kappa}-1}$  with surface gravity $\kappa=1/(2\tau_s)$. The raw two‑mode kernel diverges when integrated over $\omega'$; obtaining a finite particle number requires wave‑packet regularisation or tracing over the left‑moving sector \cite{CarlitzWilley1987}. In the superluminal regime ($\alpha>1$),
 a local horizon forms with a square-root singularity; the same Bogoliubov coefficient develops a resonant pole at $\omega=\omega'$ with coefficient independent of $\alpha$, and away from resonance the spectrum has non-thermal power-law tails. As $\alpha\to1^+$, it again connects smoothly to the luminal Beta function.  Thus $\alpha=1$ is an attracting fixed point in the space of Bogoliubov spectra: the single Beta function interpolates continuously across all $\alpha$, with the $\tau_s$-controlled thermal factor and pair-correlation width shared by both sides. The Carlitz–Willey form is precisely the near-horizon limit of the DCE pair kernel, showing that dynamical Casimir emission and analogue Hawking radiation are not separate mechanisms but limiting cases of a single moving-boundary description.

In the present superconducting circuit implementation, practical
limits on the plasma frequency and flux-modulation bandwidth mean the
effective mirror velocity cannot reliably exceed the phase velocity
$v$, so only the subluminal ($\alpha<1$) and luminal ($\alpha=1$)
regimes are experimentally accessible. For benchmark parameters
$L_{\min}=1.2\,\mathrm{mm}$, $r=3$, $\tau_s=20\,\mathrm{ps}$, the
ramp stays within the SQUID flux and plasma-frequency constraints and
yields $T_H\approx 30\,\mathrm{mK}$ and $\kappa/2\pi\approx4\,\mathrm{GHz}$.
Nevertheless, we develop the complete $\alpha\in(0,\infty)$ theory
because the singular approach from the superluminal side
($\alpha>1$) exposes the mathematical structure of the luminal fixed
point and clarifies why thermality emerges only at the luminal limit.
The asymmetry between the two sides could be tested in other
analogue-gravity platforms where superluminal flow is achievable
(e.g., Bose--Einstein condensates).

The paper is organised as follows. In Section~\ref{sec:framework} we map the CPW–SQUID boundary to the moving mirror and define the horizon condition.   In Section~\ref{sec:bogoliubov} we derive the exact Bogoliubov coefficients and the near‑horizon reduction. In Section~\ref{sec:experimental} we discuss the physical realization, flux waveforms, the validity of the Dirichlet approximation, and measurable one‑ and two‑mode spectra. We use units in which $c=\hbar=1$ unless otherwise noted.

\section{Theoretical Framework}
\label{sec:framework}

Our system is a coplanar waveguide (CPW) terminated by a flux‑tunable superconducting quantum interference device (SQUID) — the same platform used to observe the dynamical Casimir effect (DCE) \cite{Wilson2011,Johansson2009,johansson_2010}.

The CPW is a distributed microwave line supporting a quasi‑TEM (transverse electromagnetic) fundamental mode,
characterised by an inductance \(L_0\) and a capacitance \(C_0\) per unit length.
We describe the relevant degree of freedom — the electric‑field phase or flux —
by a single scalar field \(\phi(x,t)\) obeying the massless Klein–Gordon equation
in 1+1 dimensions,
\begin{equation}
\left(v^{-2}\partial_t^2 - \partial_x^2\right)\phi(x,t)=0,
\qquad v=\frac{1}{\sqrt{L_0C_0}},
\label{eq:wave_eq}
\end{equation}
where \(v\) is the phase velocity of the mode.

At the CPW–SQUID interface (\(x=0\)), the field obeys the boundary condition \cite{Johansson2009, johansson_2010}
\begin{equation}
C_J\ddot{\phi}(0,t)
+ \frac{1}{L_0}\left.\partial_x\phi(x,t)\right|_{x=0}
+ \frac{1}{L_J(t)}\,\phi(0,t) = 0,
\label{EQ:fullBC}
\end{equation}
where \(C_J\) is the effective capacitance of the SQUID,
\begin{equation}
L_J(t)\equiv L_J(\Phi(t)):= \frac{(\Phi_0/2\pi)^2}{E_J(\Phi(t))}
\end{equation}
is the (flux-tunable) Josephson inductance, \(\Phi_0=h/(2e)\)  the magnetic flux quantum, and \(E_J(\Phi(t))\) the tunable Josephson energy set by the external time-dependent magnetic flux \(\Phi(t)\).
This mixed-type boundary condition expresses current conservation (Kirchhoff's law)
at the node $x=0$:
$I_C+I_{\rm line}+I_J=0$, with
\begin{align}
I_C \equiv C_J\ddot{\phi}(0,t), \qquad 
I_{\rm line} \equiv \left.\partial_x\phi(x,t)\right|_{x=0}, \qquad 
I_J  \equiv \frac{1}{L_J(t)}\,\phi(0,t).
\end{align}
The displacement current $I_C$ represents the inertial response of the
boundary: the shunt capacitance $C_J$ resists sudden
changes in $\dot\phi$, just as a mass resists sudden changes in velocity.
The line current $I_{\rm line}$ (defined up to a sign convention) is the current that the CPW delivers to
the SQUID .
The Josephson current $I_J$ is the supercurrent through the SQUID:
for a small phase drop $\delta\phi_J=\phi(0,t)$ across the junction,
the SQUID behaves as a flux‑dependent inductor with inductance $L_J(t)$.
Because $E_J(\Phi(t))$ is tuned by the external magnetic flux, this term
provides the time‑dependent modulation that drives the DCE. In the absence of the line current \(I_{\rm line}\), the boundary
condition Eq.~\eqref{EQ:fullBC}  would reduce to a parametric oscillator with time‑dependent
natural frequency \(\omega_p(t)=1/\sqrt{L_J(t)C_J}\), parametrically
excited by the flux modulation.  The transmission‑line current
\(I_{\rm line}\) couples this oscillator to the continuum of CPW modes,
providing the channel through which parametrically generated excitations
propagate away as measurable radiation.

Consider a harmonic component
\(\phi(x,t)=\phi(x)e^{-i\omega t}\).  Equation~\eqref{EQ:fullBC} becomes
\begin{align}
-C_J\omega^2\,\phi(0,t) + \frac{1}{L_0}\left.\partial_x\phi(x,t)\right|_{x=0}
+ \frac{1}{L_J(t)} \,\phi(0,t)=0.
\end{align}
The ratio of the capacitive term to the inductive term is
\begin{equation}
L_J(t)C_J\omega^2
= \left(\frac{\omega}{\omega_p}\right)^{\!2},
\qquad
\omega_p(t) \equiv \frac{1}{\sqrt{L_J(t) C_J}}.
\end{equation}
For frequencies well below the SQUID plasma frequency,
\(\omega\ll\omega_p\), this ratio is negligible. Physically, the
displacement current \(I_C\sim C_J\omega^2\phi\) is much smaller than
the Josephson current \(I_J\sim\phi/L_J\). That is the capacitive branch
carries a negligible fraction of the total current at the interface.
Hence, in this regime the capacitance term can be dropped in Eq.~\eqref{EQ:fullBC},
yielding the Robin-type boundary condition
\begin{equation}
\left.\partial_x\phi(x,t)\right|_{x=0} + \frac{1}{L_{\rm eff}(t)}\,\phi(0,t)=0, \qquad L_{\rm eff}(t)\equiv L_J(\Phi(t))/L_0 >0,
\label{EQ:Robin-type}
\end{equation}
where \(L_{\rm eff}(t)\) defines the effective (Josephson) length scale.

This time‑dependent Robin condition is
equivalent to a moving Dirichlet mirror at \(x = L_{\rm eff}(t)\) in the
long‑wavelength limit. To see this, write the field in null coordinates
\(U = t - x/v\), \(V = t + x/v\):
\begin{align}
\phi(x,t) = F(U) + G(V).
\end{align}
At \(x=0\), the Robin condition becomes
\begin{align}
\frac{1}{v}\bigl[G'(t) - F'(t)\bigr] + \frac{1}{L_{\rm eff}(t)}\bigl[F(t) + G(t)\bigr] = 0.
\end{align}
A Dirichlet mirror moving along \(x = L_{\rm eff}(t)\) imposes
\begin{align}\label{Eq:Diri}
F\!\left(t - \frac{L_{\rm eff}(t)}{v}\right) + G\!\left(t + \frac{L_{\rm eff}(t)}{v}\right) = 0.
\end{align}
Expanding this expression for small \(L_{\rm eff}/v\) (i.e.\ for frequencies \(\omega\) satisfying
\(\omega L_{\rm eff}/v \ll 1\)) gives
\begin{align}
F(t) - \frac{L_{\rm eff}}{v}F'(t) + G(t) + \frac{L_{\rm eff}}{v}G'(t)
+ O\!\left(\frac{L_{\rm eff}^2}{v^2}\right) = 0.
\end{align}
Using \(F+G = \phi(0,t)\) and \(G'-F' = v\,\left.\partial_x\phi(x,t)\right|_{x=0}\), this reduces to
\begin{align}
\phi(0,t) + L_{\rm eff}(t)\,\left.\partial_x\phi(x,t)\right|_{x=0} + O\!\left(\frac{L_{\rm eff}^2}{v^2}\right) = 0,
\end{align}
which coincides with Eq.~\eqref{EQ:Robin-type} up to corrections of order
\((kL_{\rm eff})^2\) with \(k=\omega/v\). Crucially, the expansion involves only the spatial
delay \(L_{\rm eff}/v\) relative to the wavelength, not the temporal
variation of \(L_{\rm eff}\); therefore the equivalence holds for
arbitrary boundary speeds \(\dot L_{\rm eff}\), as long as the
long‑wavelength condition \(kL_{\rm eff}=\omega L_{\rm eff}/v \ll1\) is satisfied for all
relevant frequencies.

\begin{remark}[Relation to the SQUID--DCE literature]
The effective-length interpretation of the SQUID boundary condition,
$L_{\rm eff}=L_J/L_0$, and the static equivalence
$R(\omega)\approx-e^{2ikL_{\rm eff}}$ (reflection coefficient for a perfect mirror at \(x=L_{\rm eff}\)) for $kL_{\rm eff}\ll1$ are
standard in the superconducting DCE literature
\cite{Johansson2009,johansson_2010,Wilson2011}. In those works the
time-dependent problem is treated directly in the frequency domain:
the flux modulation enters through the kernel
$g(\omega,\omega')=\frac{1}{2\pi}\sqrt{|\omega'/\omega|}\int_{-\infty}^\infty dt\,
E_J(t)e^{-i(\omega-\omega')t}$, and the photon spectrum is obtained
by a sideband (Bogoliubov) expansion controlled by the modulation
depth $\epsilon=\delta L_{\rm eff}\omega_d/(2v)$
\cite{johansson_2010}. That route is tailored to periodic drives and
does not require, nor aim to provide, a time-domain equivalence  between the
Robin condition~\eqref{EQ:Robin-type} and a moving Dirichlet wall.

Our trajectory $L_{\rm eff}(t)$ is non-periodic (a single Fermi--Dirac
ramp), so the frequency-domain sideband machinery is not the natural
tool. Instead we work in the time domain: the null-coordinate
expansion above shows that, for frequencies satisfying
$kL_{\rm eff}=\omega L_{\rm eff}/v \ll1$, the Robin condition at $x=0$ coincides with a
Dirichlet condition at $x=L_{\rm eff}(t)$ up to
$O\bigl((kL_{\rm eff})^2\bigr)$, with no restriction on
$\dot L_{\rm eff}/v$. This licenses the use of the exact moving-mirror
Bogoliubov formalism of
Sec.~\ref{sec:bogoliubov}
\end{remark}

We consider a semi-infinite waveguide occupying \(x>L(t)\equiv L_{\rm eff}(t)= L_J(t)/L_0\)
(the SQUID sits at the origin \(x=0\); the low-frequency effective mirror
is at the moving left endpoint \(x=L(t)\)),
with boundary condition \(\phi(L(t),t)=0\).
To reveal the analogue‑gravity structure, we transform to coordinates
comoving with the boundary,
\begin{align}
\xi = x - L(t),\qquad \tau = t.
\end{align}
In these coordinates, the wave equation becomes
\begin{equation}
\frac{\partial^2\phi}{\partial\tau^2}
- 2\dot{L}\frac{\partial^2\phi}{\partial\xi\partial\tau}
+ \bigl(\dot{L}^2 - v^2\bigr)\frac{\partial^2\phi}{\partial\xi^2}
- \ddot{L}\frac{\partial\phi}{\partial\xi} = 0.
\end{equation}
Comparing this with the curved‑space wave equation
\(g^{\mu\nu}\nabla_\mu\nabla_\nu\phi=0\), we identify the inverse metric
components \(g^{\tau\tau}=1\), \(g^{\tau\xi}=-\dot{L}\), and
\(g^{\xi\xi}=\dot{L}^2-v^2\). The metric tensor is therefore
\begin{equation}
g_{\mu\nu} = -\frac{1}{v^2}
\begin{pmatrix}
\dot{L}^2-v^2 & \dot{L} \\
\dot{L} & 1
\end{pmatrix},
\end{equation}
which yields the \((1+1)\)-dimensional line element in Painlevé–Gullstrand
form \cite{painleve_1921, gullstrand_1922, barcelo_2011},
\begin{equation}
ds^2 = d\tau^2 - \frac{1}{v^2}\bigl(d\xi + \dot{L}\,d\tau\bigr)^2.
\label{Eq:PG}
\end{equation}
 The
component \(g_{\tau\tau} = (v^2 - \dot{L}^2)/v^2\) vanishes when
\(\dot{L} = v\), indicating that the Killing vector \(\partial_\tau\) becomes null
(its norm vanishes), which is the defining property of a horizon. Physically, this is the
condition where the boundary velocity equals the phase velocity of the
transmission line. In the comoving frame, outgoing wavefronts travel at
\(v-\dot{L}\); when \(\dot{L}=v\), they are frozen at the boundary and
cannot propagate to the observer. In the superconducting realisation, this
corresponds to the condition where the rate of change of the effective
electrical length matches the phase velocity of light in the guide, thereby
trapping the field and giving rise to Hawking-like radiation.


\subsection{Effective Mirror Trajectory and Surface Gravity}
\label{sec:effective_mirror}

The SQUID-terminated CPW imposes the Dirichlet condition
\(\phi(L(t),t)=0\), so the endpoint acts as a moving mirror with trajectory
\(L(t)\).  In a real superconducting line the boundary velocity cannot jump
instantaneously; the switching timescale \(\tau_s\) is set by the flux‑line
bandwidth and the SQUID plasma frequency.  We therefore take a smooth ramp
that goes from rest to a final speed \(v_f\), modelled by the regularised
profile
\begin{subequations}\label{RegTraj}
\begin{align}
\dot L(t)
          &=  \frac{v_f}{1+e^{-t/\tau_s}},
          \label{Eq:reg_vel} \qquad v_f>0, \\
L(t)      &= v_f t + v_f\tau_s\ln\!\bigl(1+e^{-t/\tau_s}\bigr) + L_{\text{min}}>0,
          \label{re_traje}
\end{align}
\end{subequations}
so that $\dot L\to 0$ for $t\ll-\tau_s$ and $\dot L\to v_f$ for $t\gg\tau_s$. 
Note that $L(t)\to L_{\min}$ as $t\to-\infty$ (mirror at rest), while 
$L(t)\approx v_f t+L_{\min}$ for $t\gg\tau_s$ (uniform motion at speed $v_f$). Here $L_{\min}>0$ is the minimum effective length of the SQUID termination, a non-zero positive offset, which will be expressed in terms of circuit parameters in Sec.~\ref{sec:experimental}.
The logarithmic term therefore provides a smooth interpolation between the two 
regimes over the switching timescale $\tau_s$.

Define the dimensionless velocity \(\beta(t)=\dot L(t)/v\).  The retarded
null coordinate after reflection is
\begin{equation}
  u(t)=t-\frac{L(t)}{v},\qquad
  \frac{du}{dt}=1-\beta(t).
\end{equation}
Depending on the final velocity \(v_f\) relative to \(v\), three regimes
arise: subluminal \((v_f<v)\), luminal \((v_f=v)\), and superluminal
\((v_f>v)\).

For subluminal velocities, \(v_f<v\), the boundary never reaches the wave
speed: \(\beta(t)<1\) for all \(t\) and no horizon forms.  Consequently
there is no analogue Hawking radiation.  Particle creation nevertheless
occurs due to the non‑adiabatic acceleration of the boundary — the
familiar DCE.  The spectrum is non‑thermal and falls
off exponentially at high frequencies, in contrast to the Planckian
spectrum of the luminal case.

In the luminal case, \(v_f=v\), the mirror approaches the speed of light
only asymptotically: for \(t\gg\tau_s\), $
  1-\beta(t) \sim\; e^{-t/\tau_s},$
so the null coordinate peels exponentially from its asymptote.
The surface gravity is defined from the conformal map between incoming and
outgoing null coordinates.  The Jacobian of this map is
\(du/dv=(1-\beta)/(1+\beta)\), and following Davies \& Fulling
\cite{Davies:1977yv} the peeling rate defines the asymptotic surface-gravity as
\begin{equation}
  \kappa\equiv \frac12\,\lim_{t\to\infty}\left| \frac{d}{dt} \ln\!\frac{1-\beta(t)}{1+\beta(t)}
  \right|
  =\frac12\,
  \lim_{t\to\infty}
  \left|
    \frac{d\ln(1-\beta)}{dt}
    -\frac{d\ln(1+\beta)}{dt}
  \right| .
\end{equation}
Because \(1+\beta\to2\) as \(t\to\infty\), the second term vanishes, leaving
\begin{equation}
  \kappa=\frac12\,\lim_{t\to\infty}\left|\frac{d}{dt}
    \ln\!\bigl(1-\beta(t)\bigr)\right|
  =\frac{1}{2\tau_s}.
\end{equation}

For the superluminal case, \(v_f>v\), the horizon crossing occurs at the
finite time \(t_h\)  where \(\dot L(t)=v\), i.e.\ \(1-\beta=0\).  Solving
\(\dot L(t_h)=v\) using \eqref{Eq:reg_vel} gives
\begin{equation}
  t_h=\tau_s\ln\!\Bigl(\frac{v}{v_f-v}\Bigr),
  \label{eq:horizon_time}
\end{equation}
which is real only for \(v_f>v\).  Expanding
\(1-\beta(t)\) around \(t_h\) gives 
\begin{align}
1-\beta(t)\approx \frac{\ddot L(t_h)}{v}(t_h-t)+\cdots.
\end{align}
 Thus we define the local surface gravity \(\kappa_\text{loc}\) from the linear term in the expansion of \(1-\beta(t)\) around \(t_h\): 
\begin{equation}\label{Eq:KapSup}
  \kappa_\text{loc} \equiv\frac12\left| \frac{d}{dt}\ln\!\bigl(1-\beta(t)\bigr)\right|_{t=t_h}
  =\frac{|\ddot L(t_h)|}{2\dot L(t_h)}
  =\frac{v_f-v}{2v_f\tau_s}.
\end{equation}
This expression is exact as a definition of the local surface gravity at the horizon crossing. Note that \(\kappa_\text{loc}\) jumps discontinuously from \(1/(2\tau_s)\) at \(v_f=v\) to zero as \(v_f\to v^+\); this discontinuity signals that for \(v_f>v\) the horizon is crossed at a finite time, causing the global null coordinate map to develop an algebraic (square‑root) singularity, and consequently the exact Bogoliubov transformation yields a non‑thermal spectrum for all \(v_f>v\), as will be shown in Sec.~\ref{sec:bogoliubov}. A finite local surface gravity is therefore necessary but not sufficient for thermality; the global structure of the trajectory — here a horizon formed at finite retarded time — plays a decisive role. This regime is not experimentally accessible in the CPW platform because driving the mirror faster than the wave speed \(v\) would require the magnetic flux \(\Phi(t)\) to vary more rapidly than the SQUID's plasma frequency and the flux-bias line can support (see Sec.~\ref{sec:experimental}); it is included here for theoretical completeness.

Both the subluminal and luminal cases are experimentally realizable in the
SQUID-terminated CPW.  The subluminal regime yields the dynamical Casimir
effect with a non‑thermal spectrum, while the luminal regime produces a
stationary thermal flux — analogue Hawking radiation — with surface gravity
\(\kappa=1/(2\tau_s)\) and temperature \(T=1/(4\pi\tau_s)\).  As a numerical example, take $\tau_s = 20\ \text{ps}$. Then $\kappa  = 2.5\times10^{10}\ \text{rad/s}$, corresponding to an analogue Hawking temperature $T_H = \hbar\kappa/(2\pi k_B) \approx 30\ \text{mK}$ (characteristic frequency $\kappa/2\pi \approx 4\ \text{GHz}$). The
experimental implementation therefore tunes the flux‑bias parameters to
achieve \(v_f=v\) for the luminal case.

Finally, we note that this protocol differs conceptually from the harmonically driven DCE experiments \cite{Wilson2011,Johansson2009}. There the effective boundary oscillates with \(|\dot L|<v\), producing a periodic but horizonless modulation whose output is broadband squeezed light. Here a single smooth sweep approaches the horizon condition, yielding a thermal-like spectrum with a well-defined temperature \(\kappa/2\pi\). 

In Sec.~\ref{sec:bogoliubov}, we treat all three cases analytically, but the experimental proposal in Sec.~\ref{sec:experimental} focuses on the luminal regime.

\section{Bogoliubov Transformation and Particle Spectrum}
\label{sec:bogoliubov}

We obtain the amplitude for converting an incident mode of frequency $\omega'$ to a reflected mode of frequency $\omega$ from the reflection coefficient and the Doppler shift relation. Following the standard moving-mirror formalism \cite{birrell_davies_1982, FullingDavies1976,Davies:1977yv}, we write the Bogoliubov coefficient $\beta_{\omega\omega'}$ as the Fourier transform of the phase factor $e^{i\omega p(u)}$:
\begin{equation}
\beta_{\omega\omega'} = -\frac{1}{2\pi}\sqrt{\frac{\omega'}{\omega}}
\int_{-\infty}^{\infty} du\; e^{-i\omega p(u) + i\omega' u}, 
\label{eq:beta_def}
\end{equation}
where $p(u)=t(u)+L(t(u))/v$ is the retarded time of the reflected ray — the inverse of $u = t - L(t)/v$. The particle creation spectrum for mode \(\omega\) is then \(N_\omega = \int d\omega'\, |\beta_{\omega\omega'}|^2\).

For our trajectory Eq.~\eqref{re_traje}, the relation $u = t - L(t)/v$ becomes
\begin{align}\label{EQ:ReTi}
u  = (1-\alpha) t - \alpha\tau_s \ln\!\bigl(1+e^{-t/\tau_s}\bigr) - \frac{L_{\text{min}}}{v},
\end{align}
where $\alpha \equiv v_f/v$ is the dimensionless final velocity. The constant
term $-L_{\min}/v$ shifts both $u$ and $p(u)=t+L/v$ by the same amount, so the
Fourier integral Eq.~\eqref{eq:beta_def} acquires an overall phase
$e^{-i(\omega+\omega')L_{\min}/v}$, which drops out of $|\beta_{\omega\omega'}|^2$;
we omit it in the following analysis.
The behaviour of \(u(t)\) depends sensitively on \(\alpha\).  For $\alpha<1$, $u(t)$ is strictly increasing: at early times the
logarithm cancels the linear term and \(u\simeq t\) (up to the constant \(-L_{\min}/v\)), while at late times
$u\simeq(1-\alpha)t$, so $u$ runs from $-\infty$ to $+\infty$ and
$t\mapsto u$ is a bijection of $\mathbb{R}$.  For $\alpha=1$ the linear
term vanishes and $u(t)=-\tau_s\ln(1+e^{-t/\tau_s})-L_{\min}/v$ increases
monotonically from $-\infty$ to the finite value
$u_{\max}=-L_{\min}/v$, attained only as $t\to\infty$; the map is injective
with image $(-\infty,u_{\max})$, and the horizon sits at infinite retarded
time.  Inverting the relation gives
\begin{equation}
p(u)=-2\tau_s\ln\!\bigl(e^{-(u+L_{\min}/v)/\tau_s}-1\bigr)-u,
\label{eq:p_luminal}
\end{equation}
which is singular at $u=u_{\max}$: continuing past the branch cut,
$\operatorname{Im}p=\mp2\pi\tau_s$, so the two sheets differ by
$e^{-4\pi\omega\tau_s}=e^{-\omega/T_H}$ with $T_H=1/(4\pi\tau_s)$.  This
is the origin of the thermal spectrum in the luminal case.  For $\alpha>1$
the coefficient $(1-\alpha)$ in Eq.~\eqref{EQ:ReTi} is negative, so $u(t)$
rises to a maximum and then decreases; the maximum is at the horizon time
$t_h$ defined by $\dot L(t_h)=v$ [Eq.~\eqref{eq:horizon_time}], and
outgoing rays emitted after this instant cannot reach an external observer.
The turning point is a square-root branch point of $p(u)$, the same
structure as Eq.~\eqref{eq:p_luminal} but now at finite $t_h$.  We analyse the
Bogoliubov spectrum in each regime in turn.

%

\subsection{Subluminal regime ($\alpha < 1$)}

We first consider the subluminal regime, $v_f < v$, where the mirror speed never exceeds the wave speed and no horizon forms. The function $u(t) = t - L(t)/v$ is strictly monotonic ($u'(t)\geq 1-\alpha > 0$) and analytic, so $t(u)$ exists for all real $u$.  

We evaluate the integral in Eq.~\eqref{eq:beta_def} by the method of stationary phase. Changing variable from \(u\) to \(t$ in Eq.~\eqref{eq:beta_def}, we obtain:
\begin{align}\label{t-intgral}
\beta_{\omega\omega'} = -\frac{1}{2\pi}\sqrt{\frac{\omega'}{\omega}}
\int_{-\infty}^{\infty} dt\, u'(t)\, e^{i\Phi(t)},\qquad
\Phi(t) = (\omega'-\omega)t - (\omega+\omega')\frac{L(t)}{v}.
\end{align}
The stationary phase condition $\Phi'(t)=0$ gives
\begin{align}
\frac{\omega'}{\omega} = \frac{1+\dot L(t)/v}{1-\dot L(t)/v}\, ,
\end{align}
which for our Fermi--Dirac velocity profile Eq.~\eqref{Eq:reg_vel}
is strictly increasing from $1$ (as $t\to -\infty$) to $(1+\alpha)/(1-\alpha)$ (as $t\to +\infty$). Hence for any pair of frequencies satisfying
\begin{align}
1 < \frac{\omega'}{\omega} < \frac{1+\alpha}{1-\alpha},
\end{align}
the stationary-phase condition has exactly one solution $t_0$ and for which the leading-order result is
\begin{equation}
\beta_{\omega\omega'} \approx -\frac{1}{2\pi}\sqrt{\frac{\omega'}{\omega}}\,
u'(t_0)\, e^{i\Phi(t_0)}\sqrt{\frac{2\pi}{|\Phi''(t_0)|}}\, e^{-i\pi/4},
\label{eq:subluminal_sp}
\end{equation}
where $|\Phi''(t_0)|=(\omega+\omega')\ddot L(t_0)/v$. Taking the modulus squared and collecting Eq.~\eqref{Eq:reg_vel}, we obtain
\begin{equation}
|\beta_{\omega\omega'}|^2 \approx
\frac{2\tau_s \alpha}{\pi} \,
\frac{\omega' \omega}{(\omega'^2-\omega^2)\,[(\alpha-1)\omega' + (\alpha+1)\omega]},
\label{eq:subluminal_beta}
\end{equation}
where we used $\ddot L = \frac{1}{\tau_s}\dot L(1-\dot L/(\alpha v))$ for our profile. 
This expression holds as long as the stationary point $t_0$ lies within the acceleration region $|t_0| \lesssim \tau_s$, where $\ddot L(t)$ is appreciable; outside this range $\ddot L\to0$ and the integral is instead dominated by endpoints (the exact Beta-function form below covers all regimes). The spectral shape is determined entirely by the mirror trajectory. (The factor $|\beta_{\omega\omega'}|^2$ has dimension $\text{time}^2$, consistent with the definition Eq.~\eqref{eq:beta_def} where the integral over $u$ supplies a factor of time.)

In the high-frequency asymptotics $\omega'\gg 1/\tau_s$, the integral Eq.~\eqref{eq:beta_def} is dominated by the singularity of $p(u)$ closest to the real axis. Changing variable to $t$ via $u = t - L(t)/v$, we obtain
\begin{equation}
\beta_{\omega\omega'} = -\frac{1}{2\pi}\sqrt{\frac{\omega'}{\omega}}
\int_{-\infty}^{\infty} dt\; f(t)\, e^{iB\omega' t},
\label{eq:subluminal_highfreqI}
\end{equation}
where
\begin{align}
f(t)=\bigl(1-\tfrac{\dot{L}(t)}{v}\bigr)\,
\exp\!\bigl[iA\omega t + i(\omega+\omega')\alpha\tau_s\ln(1+e^{-t/\tau_s})\bigr],
\end{align}
with $A=1+\alpha$, $B=1-\alpha>0$. The function $f(t)$ is analytic except for logarithmic branch points at $t=i\pi\tau_s(2n+1),\; n\in\mathbb{Z}$. Closing the contour in the upper half-plane and deforming it around the branch cut from the nearest singularity at $t=i\pi\tau_s$ yields the leading asymptotic behaviour
\begin{equation}
|\beta_{\omega\omega'}|^2 \sim \frac{C}{\omega\,\omega'^{\,2}}\,
e^{-2\pi\tau_s(1-\alpha)\omega'},\qquad \omega'\gg\frac{1}{\tau_s},
\label{eq:subluminal_highfreqII}
\end{equation}
with $C$ a $\omega'$-independent constant (depending on $\alpha,\tau_s$). This exponential suppression reflects the analytic nature of the mirror trajectory: high-frequency modes are not efficiently excited because the mirror's acceleration is smooth on the time scale $\tau_s$. This asymptotic formula fails in the limit $\alpha\to0^+$ (including the endpoint $\alpha=0$), because the contour deformation and branch-point analysis of Eq.~\eqref{eq:subluminal_highfreqI} break down: the integrand reduces to the entire pure exponential $e^{i(\omega-\omega')t}$, with no branch cuts. At exactly $\alpha=0$ the mirror is static, giving $\beta_{\omega\omega'}\propto\delta(\omega-\omega')$ --- no off-diagonal particle production ($\omega\neq\omega'$ yields zero). For small $\alpha>0$ the high-frequency exponential suppression is strongest near this limit and weakens as $\alpha\to1^-$, where an effective horizon forms.

To make the scales concrete, consider $\alpha=0.5$ and $\tau_s=20$~ps
(the same switching time used in Sec.~\ref{sec:effective_mirror}).
The exponential suppression in Eq.~\eqref{eq:subluminal_highfreqII}
sets in above the characteristic angular frequency
$\omega'_c = 1/[2\pi\tau_s(1-\alpha)] \approx 1.6\times10^{10}$~rad/s,
corresponding to $f'_c = \omega'_c/2\pi \approx 2.5$~GHz.
Modes with $\omega' \gg \omega'_c$ are suppressed by $e^{-\omega'/\omega'_c}$.
For comparison, typical superconducting DCE experiments operate in the
microwave range ($\omega/2\pi\sim 5$--$15$~GHz)~\cite{Wilson2011,Johansson2009,johansson_2010}.
With our parameters this lies above $f'_c$, so the exponential
suppression would predominantly affect the upper end of this band,
while lower-frequency modes remain populated.
However, the cutoff frequency can be tuned by varying $\alpha$: for example,
$\alpha=0.8$ ($0.85$) gives $f'_c\approx 6.3$~GHz ($8.4$~GHz),
placing the exponential suppression directly within the typical DCE band.
Larger $\alpha$ (i.e.\ a faster asymptotic mirror speed) pushes the cutoff
to higher frequencies, attenuating the upper end of the
microwave band while leaving lower-frequency modes populated.

In the low-frequency asymptotics $\omega'\ll 1/\tau_s$, the factor $e^{iB\omega' t}$ in Eq.~\eqref{eq:subluminal_highfreqI} varies slowly. Setting $\omega'=0$ in the integrand gives to leading order
\begin{equation}
|\beta_{\omega\omega'}|^2 \sim \frac{\omega'}{\omega}\,\mathcal C(\omega),\qquad \omega'\ll\frac{1}{\tau_s},
\label{Eq:sub_lowfreq}
\end{equation}
where $\mathcal C(\omega)$ is a dimensionless constant arises from the $\omega$-dependent terms in the integrand evaluated at $\omega' = 0$.
Unlike the case of a mirror with a sudden onset, the smooth Fermi--Dirac trajectory causes $|\beta|^2$ to vanish as $\omega'\to0$, so the total particle number $N_\omega = \int d\omega'\,|\beta|^2$ is infrared finite.

\subsubsection{Exact Evaluation}
Although the stationary-phase method captures the leading behaviour, we can evaluate the integral Eq.~\eqref{t-intgral} in closed form for any $\alpha<1$. Collecting Eq.~\eqref{RegTraj} and using the Jacobian factor $u'(t)=1-\frac{\dot L(t)}{v}$
we obtain the Bogoliubov coefficient
\begin{equation}
\beta_{\omega\omega'} = -\frac{1}{2\pi}\sqrt{\frac{\omega'}{\omega}}
\int_{-\infty}^{\infty} dt\;\frac{(1-\alpha)+e^{-t/\tau_s}}{1+e^{-t/\tau_s}}
\exp\!\Bigl[i\Omega t-i\gamma\ln\!\bigl(1+e^{-t/\tau_s}\bigr)\Bigr], 
\label{eq:beta_x}
\end{equation}
where 
\begin{align}
 \Omega \equiv \omega'(1-\alpha)-\omega(1+\alpha), \qquad \gamma\equiv\alpha\tau_s(\omega+\omega').
\end{align}
Setting $x=e^{-t/\tau_s}$ separates the integral into two Euler Beta functions:
\begin{equation}
\beta_{\omega\omega'} = -\frac{\tau_s}{2\pi}\sqrt{\frac{\omega'}{\omega}}\,
\frac{1}{\Gamma(1+ib)}
\Bigl[ (1-\alpha)\,\Gamma(-ia)\,\Gamma\bigl(1+i(a+b)\bigr)
+ \Gamma(1-ia)\,\Gamma\bigl(i(a+b)\bigr) \Bigr], 
\label{eq:beta_exact}
\end{equation}
where we defined the dimensionless frequency parameters as
\begin{subequations}\label{eq:a&b}
\begin{align}
a &\equiv \Omega\tau_s = \tau_s\bigl[\omega'(1-\alpha)-\omega(1+\alpha)\bigr],\\
b &\equiv \gamma = \alpha\tau_s(\omega+\omega'),\qquad a+b = \tau_s(\omega'-\omega).
\end{align}
\end{subequations}
This exact expression is valid for all $\omega,\omega'>0$ and any $\alpha<1$. Simple poles occur at $a=0$ (i.e.\ $\omega'=\omega\frac{1+\alpha}{1-\alpha}$) and $a+b=0$ (i.e.\ $\omega'=\omega$), which correspond precisely to the stationary-phase and resonance conditions identified earlier.

The Bogoliubov transformation encoded in $\beta_{\omega\omega'}$ mixes positive- and negative-frequency modes, producing a two-mode squeezed state --- the same mechanism identified in superconducting DCE experiments~\cite{Wilson2011,Johansson2009,johansson_2010}. While the spectral shape differs from the discrete sideband structure of harmonic driving, the underlying parametric mixing of vacuum modes by a time-dependent boundary produces the same two-mode squeezing; here, however, the single Fermi--Dirac sweep yields a continuous broadband spectrum rather than discrete sidebands.

\subsubsection*{High-frequency exponential suppression}
For $\omega'\gg1/\tau_s$, the dominant behaviour of Eq.~\eqref{eq:beta_exact} follows from the asymptotic modulus of Gamma functions: using $|\Gamma(iy)|^2=\pi/(|y|\sinh\pi|y|)$ and $|\Gamma(1+ib)|^2=\pi|b|/\sinh\pi|b|$,
\begin{subequations}\label{eq:exact_highfreq}
\begin{align}
|\beta_{\omega\omega'}|^2 
&\sim \frac{\omega'}{\omega}\,
\frac{\pi}{|a|\,|a+b|\,|b|}\,
e^{-\pi(|a|+|a+b|-|b|)} \\
&\sim \frac{C}{\omega\,\omega'^2}\,
\exp\!\bigl[-2\pi\tau_s(1-\alpha)\omega'\bigr],
\end{align}
\end{subequations}
in agreement with the contour-deformation result Eq.~\eqref{eq:subluminal_highfreqII}. The suppression is therefore entirely governed by the decay of $\Gamma(\pm ia)$ for large imaginary argument.

\subsubsection*{Low-frequency behaviour from exact expression}
Taking $\omega'\to0^+$ in Eq.~\eqref{eq:beta_exact} with $A\equiv\tau_s\omega$ fixed, the dimensionless parameters become
\begin{align}
a\to -A(1+\alpha),\qquad b\to\alpha A,\qquad a+b\to -A.
\end{align}
All Gamma functions are finite for $A>0$, so the bracket on the right-hand side of Eq.~\eqref{eq:exact_highfreq} reduces to a pure function of $\omega$:
\begin{align}
C_0(\omega)\equiv (1-\alpha)\,\Gamma\!\bigl(iA(1+\alpha)\bigr)\,\Gamma(1-iA)
+\Gamma\!\bigl(1+iA(1+\alpha)\bigr)\,\Gamma(-iA).
\end{align}
Hence we obtain
\begin{align}
\beta_{\omega\omega'} \xrightarrow{\omega'\to0}
-\frac{\tau_s}{2\pi}\sqrt{\frac{\omega'}{\omega}}\,
\frac{C_0(\omega)}{\Gamma(1+i\alpha A)}.
\end{align}
Using $|\Gamma(1+iy)|^{-2}=\sinh(\pi y)/(\pi y)$, the squared modulus is
\begin{align}
|\beta_{\omega\omega'}|^2 &\xrightarrow{\omega'\to0}
\frac{\tau_s^2}{4\pi^2}\,\frac{\omega'}{\omega}\,
\frac{|C_0(\omega)|^2}{|\Gamma(1+i\alpha A)|^2} = \frac{\omega'}{\omega}\mathcal C(\omega)\,
\label{EQ:lowfreq_ex}
\end{align}
where 
\begin{align}
\mathcal C(\omega)\equiv
\frac{\tau_s}{4\pi^3\alpha\,\omega}\,
\sinh(\pi\alpha\tau_s\omega)\,
\left|
C_0(\omega)
\right|^2
.
\end{align}
This is the exact low‑frequency limit, confirming the linear scaling in $\omega'$ anticipated in Eq.~\eqref{Eq:sub_lowfreq}.

The linear dependence on $\omega'$ guarantees that the total particle number $N_\omega=\int_0^\infty d\omega'\,|\beta|^2$ is convergent at the lower limit, establishing infrared finiteness. In the static limit $\alpha\to0$, one may expand $\sinh(\pi\alpha\tau_s\omega)\sim\pi\alpha\tau_s\omega$; the two Gamma terms inside $C_0(\omega)$ then partially cancel through the identity $\Gamma(1+iy)\Gamma(-iy)=-\pi/(y\sinh\pi y)$, leaving $\mathcal C(\omega)\to0$. This is consistent with the absence of particle production for a static mirror. Finally, we note that when $\tau_s\omega$ is a positive integer, $\Gamma(-i\tau_s\omega)$ diverges. However, this is an artefact of the strict $\omega'\to0$ expansion: the full integral Eq.~\eqref{eq:beta_exact} remains finite for all $\omega,\omega'>0$, and the apparent divergence is resolved by retaining the leading $\omega'$ dependence in the Gamma arguments.

\subsubsection*{Stationary-phase limit}
Writing the integrand in Eq.~\eqref{eq:beta_x} as $g(x)e^{\phi(x)}$ with $\phi(x)=-ia\ln x-ib\ln(1+x)$, the saddle point $\phi'(x_0)=0$ gives
\begin{equation}
x_0 = -\frac{a}{a+b} = e^{-t_0/\tau_s}.
\end{equation}
For $1<\omega'/\omega<(1+\alpha)/(1-\alpha)$ one has $x_0\in(0,\infty)$ and the Gaussian integral around $x_0$ reproduces exactly the stationary-phase formula Eq.~\eqref{eq:subluminal_sp}. The exact Beta-function result Eq.~\eqref{eq:beta_exact} is the full resummation of this saddle plus all non-Gaussian corrections. 

The two boundaries of this window correspond to the poles of the Gamma functions in Eq.~\eqref{eq:beta_exact}: at the lower edge $\omega'=\omega$ ($a+b=0$) the pole of $\Gamma(i(a+b))$ reflects the fact that the saddle escapes to $x_0\to\infty$; at the upper edge $\omega'=\omega(1+\alpha)/(1-\alpha)$ ($a=0$) the pole of $\Gamma(-ia)$ signals the saddle coalescing with the origin. Away from this window --- in particular for the low-frequency limit $\omega'\to0$ with fixed $\omega$ --- both $a$ and $a+b$ are nonzero, the Gamma functions are regular, and the expansion used to derive Eq.~\eqref{Eq:sub_lowfreq} is fully justified.

\subsubsection*{Limit $\alpha\to1^{-}$ and recovery of the luminal result}
From Eq.~\eqref{eq:a&b}, we see that as $\alpha \to 1^{-}$, the parameter $a$ approaches $-2\omega\tau_s$, while $b \to \tau_s(\omega+\omega')$ and $a+b$ stays unchanged. Crucially, the prefactor $(1-\alpha)$ in Eq.~\eqref{eq:beta_exact} multiplies $\Gamma(-ia)$. Since $a$ tends to a finite negative value, $\Gamma(-ia)$ is finite and non-zero. Therefore the term $(1-\alpha)\Gamma(-ia)$ simply vanishes linearly as $\alpha\to1$.
 The second term survives, giving
\begin{equation}
\beta_{\omega\omega'} 
\xrightarrow{\alpha\to1^{-}}
-\frac{\tau_s}{2\pi}\sqrt{\frac{\omega'}{\omega}}\,
B\bigl(1+2i\tau_s\omega,\,-i\tau_s(\omega-\omega')\bigr),
\label{eq:beta_luminal_limit}
\end{equation}
using the Euler Beta function
\begin{equation}
B\bigl(1+2i\tau_s\omega,\,-i\tau_s(\omega-\omega')\bigr)
= \frac{\Gamma(1+2i\tau_s\omega)\,\Gamma(-i\tau_s(\omega-\omega'))}
{\Gamma(1+i\tau_s(\omega+\omega'))}.
\end{equation}
This matches the exact Bogoliubov coefficient for the luminal case ($\alpha=1$) that we discuss in the next section. Thus the subluminal formula Eq.~\eqref{eq:beta_exact} correctly interpolates to the horizon-forming limit. Taking the near-horizon limit $|u|\ll\tau_s$ of Eq.~\eqref{eq:beta_luminal_limit} recovers the Carlitz–Willey kernel Eq.~\eqref{Eq:near_hori} with surface gravity $\kappa=1/(2\tau_s)$.

\subsection{Luminal regime ($\alpha = 1$)}

We now turn to the luminal regime, $\alpha = 1$, where the mirror
asymptotically reaches the wave speed.  The horizon sits at the endpoint of
the retarded-time domain: from Eq.~\eqref{eq:retarT},
$p'(u)=(1+e^{u/\tau_s})/(1-e^{u/\tau_s})$ tends to unity as
$u\to-\infty$, which is the rest frame, and diverges as $u\to0^-$, so the
mirror becomes luminal only in the infinite future, $p\to+\infty$.  The
retarded time becomes logarithmic:\footnote{This luminal trajectory
$p(u)=u-2\tau_s\ln(1-e^{u/\tau_s})$ is a new exactly solvable moving-mirror
model, distinct from the eternal exponential horizon of
Carlitz--Willey~\cite{CarlitzWilley1987}, the Lambert-$W$ null-shell mirrors
of Good~et~al.~\cite{good_anderson_evans2013,good_anderson_evans2015a,good_anderson_evans2015b},
the finite-energy Walker--Davies class~\cite{walker1985}, and the
cosh/artanh log-horizon models of
Calogeracos~\cite{calogeracos2002a,calogeracos2002b}.  Unlike all of these it
retains an inertial past, $p'\to1$ as $u\to-\infty$, so the exact kernel is
infrared finite, $|\beta|^2\propto\omega'$ as $\omega'\to0$, while the
switching timescale $\tau_s$ enters the thermal factor explicitly.  It thus
provides an independent closed-form Beta-function case with a controlled
rise profile.}
\begin{align}\label{eq:retarT}
p(u) = u - 2\tau_s \ln\!\bigl(1 - e^{u/\tau_s}\bigr),\qquad u<0,
\end{align}
or equivalently $p(u) = -u - 2\tau_s\ln(e^{-u/\tau_s}-1)$.  Substituting
$x = e^{u/\tau_s}$ in Eq.~\eqref{eq:beta_def} and restricting the
integration to \(u<0\), we obtain the exact result
\begin{equation}
\beta_{\omega\omega'} = -\frac{\tau_s}{2\pi}\sqrt{\frac{\omega'}{\omega
}}\,
B\!\bigl(i\Delta\tau_s,\,1+2i\omega\tau_s\bigr),\qquad \Delta = \omega'-\omega,
\label{eq:luminal_beta}
\end{equation}
where $B(a,b)=\Gamma(a)\Gamma(b)/\Gamma(a+b)=B(b,a)$ is the Euler beta
function.  The modulus squared is
\begin{equation}
|\beta_{\omega\omega'}|^2 =
\frac{\tau_s\,\omega'}{2\pi\,|\omega'^2-\omega^2|}\,
\frac{\sinh(\pi(\omega'+\omega)\tau_s)}{\sinh(\pi|\omega'-\omega|\tau_s)\,\sinh(2\pi\omega\tau_s)}.
\label{ex_beta}
\end{equation}

The modulus squared contains a thermal factor
$\frac{2\pi\omega\tau_s}{\sinh(2\pi\omega\tau_s)}$ and a
correlation-broadening factor
$\frac{2\pi|\Delta|\tau_s}{\sinh(\pi|\Delta|\tau_s)}$.  The latter controls
the width of the pair correlation: for $|\Delta|\tau_s \ll 1$ the factor is
approximately $2$ (no suppression), while for $|\Delta|\tau_s \gg 1$ it
decays as $e^{-\pi|\Delta|\tau_s}$, giving a characteristic width
$\Delta\omega' \sim 1/\tau_s$.  This width reflects the finite acceleration
duration --- a longer ramp gives sharper correlations.  The thermal factor
similarly restricts $\omega \lesssim 1/\tau_s$.

\subsubsection{Near-horizon limit and thermality}

Very close to the turning point, $|u|\ll\tau_s$, the logarithmic term in
$p(u)$ Eq.~\eqref{eq:retarT} dominates the linear term when
$2\tau_s\ln(\tau_s/|u|)\gg|u|$.  In this regime we may approximate
\begin{align}
p(u)\approx p_0(u)= -2\tau_s\ln(-u/\tau_s)= -\frac{1}{\kappa}\ln(-\kappa u),
\qquad \kappa=\frac{1}{2\tau_s},
\end{align}
where the two forms differ by the additive constant $2\tau_s\ln2$,
immaterial for $|\beta|^2$.  Plugging $p_0$ into Eq.~\eqref{eq:beta_def}
gives
\begin{align}
\beta_{\omega\omega'}^{(0)} = -\frac{1}{2\pi}\sqrt{\frac{\omega'}{\omega}}
\int_{-\infty}^0 du\,(-\kappa u)^{i\omega/\kappa}\,e^{i\omega'u}.
\end{align}
Changing variable $v=-\kappa u$ and evaluating the resulting Gamma-function
integral with the retarded rotation appropriate to the creation coefficient
gives
\begin{align}
\beta_{\omega\omega'}^{(0)} = -\frac{1}{2\pi\kappa}\sqrt{\frac{\omega}{\omega'}}\,
e^{-\pi\omega/(2\kappa)}\,
\Gamma\!\Bigl(-\frac{i\omega}{\kappa}\Bigr)
\Bigl(\frac{\omega'}{\kappa}\Bigr)^{i\omega/\kappa},
\end{align}
whose modulus squared is
\begin{align}\label{Eq:near_hori}
|\beta_{\omega\omega'}^{(0)}|^2 = \frac{1}{2\pi\kappa\,\omega'}\,\frac{1}{e^{2\pi\omega/\kappa}-1}.
\end{align}
The choice of rotation is fixed by the far-past behaviour: there
$p_0'\to0$ and the phase is $i(\omega'-\omega)u$ with $u<0$, so the
creation coefficient requires $\Delta\to\Delta+i0$.  The opposite rotation
returns the absorption kernel $(2\pi\kappa\omega')^{-1}(1+N_\omega)$, with
$N_\omega=1/(e^{2\pi\omega/\kappa}-1)$; only the former is the particle
number.  Equation~\eqref{Eq:near_hori} is the Carlitz--Willey near-horizon
kernel~\cite{CarlitzWilley1987}.  The outgoing frequency $\omega$ carries a
Planck factor at temperature
$T_H = \frac{\hbar\kappa}{2\pi k_B} = \frac{\hbar}{4\pi k_B\tau_s}$, while
the incoming frequency $\omega'$ appears with a spectral weight
$1/(2\pi\kappa\omega')$.  This kernel is not a per-mode occupation number;
the integral $\int_0^\infty d\omega'\,|\beta^{(0)}|^2$ diverges
logarithmically at both ends.  At $\omega'\to0$ the divergence is an
artefact of the near-horizon form itself: $p_0'\to0$ as $u\to-\infty$, so
$p_0$ has no inertial past, hence no rest frame and no infrared scale.  At
$\omega'\to\infty$ it reflects the logarithmic branch point of $p_0$ at
$u=0$, where $p_0'\to\infty$; the exact trajectory has the same branch
point, so the exact expression inherits this tail.  Such a divergence is
expected for an idealised eternal horizon: the mirror radiates forever, and
the total number of particles in any outgoing mode is infinite.  For our
exact trajectory, the linear term in $p(u)$ restores the inertial past,
$p'\to1$ as $u\to-\infty$, and regularises the infrared, yielding
$|\beta|^2\propto\omega'$ as $\omega'\to0$, but the ultraviolet log
divergence remains.

Carlitz and Willey~\cite{CarlitzWilley1987} showed that for the exact
exponential trajectory $p(u)=-\kappa^{-1}e^{-\kappa u}$, the finite Planck
spectrum $N_\omega = 1/(e^{2\pi\omega/\kappa}-1)$ is obtained by
diagonalising the mixing of right- and left-moving modes (their
Eqs.~3.31--3.33) and tracing over the left-moving sector, rather than by
directly integrating the raw kernel $|\beta_{\omega\omega'}|^2$.

For our luminal mirror $p(u)=u-2\tau_s\ln(1-e^{u/\tau_s})$, the exact
Beta-function expression Eq.~\eqref{ex_beta} encodes both the thermal factor
and the pair-correlation structure.  For $\omega'>\omega$ it admits the form\footnote{The identity is elementary.  Setting
$a=2\pi\omega\tau_s$ and $b=2\pi\Delta\tau_s$, the hyperbolic ratio in
Eq.~\eqref{ex_beta} is $\sinh(a+b/2)/[\sinh a\,\sinh(b/2)]$; multiplying
numerator and denominator by $4e^{-(a+b/2)}$ gives
$2(1-e^{-2a-b})/[(1-e^{-2a})(1-e^{-b})]$, which equals
$2[1+N_\omega+n(\Delta)]$ once the two Planck factors are placed over the
common denominator.  The restriction $\omega'>\omega$ is essential: for
$\omega'<\omega$ the reduction proceeds through
$\sinh(\pi(\omega-\omega')\tau_s)$ and the result does not take this form.}
\begin{equation}\label{eq:decomp}
|\beta_{\omega\omega'}|^2=
\frac{\tau_s\,\omega' \bigl[1+N_\omega+n(\Delta)\bigr]}{\pi(\omega'^2-\omega^2)}\,
,
\qquad
N_\omega=\frac{1}{e^{4\pi\omega\tau_s}-1},\quad
n(\Delta)=\frac{1}{e^{2\pi\Delta\tau_s}-1},
\end{equation}
consisting of a vacuum term, a term carrying the Planck factor at
$T=1/(4\pi\tau_s)=\kappa/2\pi$, and a term depending only on the detuning
$\Delta=\omega'-\omega$.
And in the near-resonant limit \(\omega'\to\omega\), \(\omega'^2-\omega^2\simeq2\omega\Delta\), giving 
\begin{align}
|\beta_{\omega\omega'}|^2\simeq \frac{\tau_s}{2\pi\Delta}[1+N_\omega+n(\Delta)],
\end{align}
which is the near-resonance thermal/Hawking form.
The thermal factor is therefore exact rather than an artefact of the
near-horizon approximation, and it carries the correct
spontaneous-to-stimulated ratio at $T=1/(4\pi\tau_s)=\kappa/2\pi$.  This is
precisely the input consumed by the Carlitz--Willey diagonalisation of
right- and left-moving sectors; we do not repeat that diagonalisation here,
but Eq.~\eqref{eq:decomp} shows that the Planck-distributed thermal factor
with the correct Bose weights is present in the exact kernel, not merely in
its near-horizon limit.

The raw mode sum $\int_0^\infty d\omega'\,|\beta_{\omega\omega'}|^2$ is
nevertheless divergent at both ends.  At large $\omega'$ the exact
expression falls as
\begin{equation}
|\beta_{\omega\omega'}|^2 \sim
\frac{\tau_s}{2\pi\omega'}\,\frac{1}{\sinh(2\pi\omega\tau_s)},
\qquad \omega'\gg\omega,\,1/\tau_s,
\end{equation}
the same $1/\omega'$ weight as the near-horizon kernel, inherited from the
branch point at $u\to0^-$; the total number of particles emitted into a
fixed outgoing mode is therefore formally infinite, as for any eternally
accelerating mirror.  At $\omega'=\omega$ the exact expression has a double
pole,
\begin{equation}
|\beta_{\omega\omega'}|^2 \sim \frac{1}{4\pi^2(\omega'-\omega)^2}.
\end{equation}
Equation~\eqref{eq:decomp} identifies its origin: the density-of-states
factor $\omega'/(\omega'^2-\omega^2)\to1/(2\Delta)$ and the Bose
enhancement $n(\Delta)\to1/(2\pi\Delta\tau_s)$ are separately singular at
exact degeneracy, and their product is the pole, with the $\omega$ and
$\tau_s$ dependence cancelling.  The divergence is thus physical rather than
distributional: an eternally radiating mirror populates the degenerate
channel without bound, and the emission rate per unit $\Delta$ is finite
while the integrated count is not.  Both divergences are absent for $\alpha<1$: the trajectory is inertial at
both ends, no horizon forms, and $|\beta_{\omega\omega'}|^2$ falls
exponentially at large $\omega'$ with no degenerate enhancement at
$\omega'=\omega$.  The thermal factor, which depends on $\omega$ alone, is
not their source.
 In contrast to the
near-horizon kernel Eq.~\eqref{Eq:near_hori}, the exact expression is
infrared finite: as $\omega'\to0$, $|\beta|^2\propto\omega'$, a consequence
of the linear term in $p(u)$ restoring the inertial past.  A finite particle
number emerges only after tracing over the left-moving sector, as in
Carlitz--Willey~\cite{CarlitzWilley1987}, which yields the Planck spectrum
$N_\omega=1/(e^{4\pi\omega\tau_s}-1)$.

\subsection{Superluminal regime ($\alpha>1$): horizon and spectrum}

We consider $\alpha=v_f/v>1$, where the mirror outruns its own radiation and forms a horizon at finite retarded time $u_h$. The map $u(t)=t-L(t)/v$ peaks at $t_h$ satisfying $e^{-t_h/\tau_s}=\alpha-1$, with physical ingoing domain $t\in(-\infty,t_h]$ ($u\in(-\infty,u_h]$, $u'>0$). Starting from Eq.~\eqref{eq:beta_def}, we change variable from $u$ to $t$ using $du = u'(t)\,dt$ and restrict the integration to $t \in (-\infty, t_h]$, followed by a change of variable to $x$ with $x=e^{-t/\tau_s}$ to obtain
\begin{align}
\beta_{\omega\omega'} = \frac{\tau_s}{2\pi}\sqrt{\frac{\omega'}{\omega}}
\int_{\alpha-1}^{\infty} dx\,
\left(\frac{x-(\alpha-1)}{x(1+x)}\right)\,
x^{i\tau_s[\omega(1+\alpha)+\omega'(\alpha-1)]}\,
(1+x)^{-i\tau_s\alpha(\omega+\omega')}.
\label{super_xinteg}
\end{align}
The integral can be evaluated exactly by the substitution $t = (x-(\alpha-1))/(x+1)$, which maps $x\in[\alpha-1,\infty)$ to $t\in[0,1]$. After simplification we find
\begin{subequations}
\begin{align}
\beta_{\omega\omega'} = \frac{\tau_s}{2\pi}\sqrt{\frac{\omega'}{\omega}}\,
\alpha^{1+ib}\,(\alpha-1)^{ia-1}\,
\frac{i}{\nu(1-i\nu)}\,
{}_2F_1\!\bigl(1-ia,\,2;\,2-i\nu;\,-\tfrac{1}{\alpha-1}\bigr),
\label{super_exact_Eva}
\end{align}
where we have introduced
\begin{align}
a &= \tau_s[\omega(1+\alpha)+\omega'(\alpha-1)],\\
b &= -\tau_s\alpha(\omega+\omega'),\\
\nu &= a+b = \tau_s(\omega-\omega').
\end{align}
\end{subequations}

\subsubsection{Resonant pole at $\omega=\omega'$}

At $\nu=0$ the hypergeometric in Eq.~\eqref{super_exact_Eva} reduces to
\begin{align}
{}_2F_1(1-ia,2;2;-\tfrac{1}{\alpha-1})
= \left(\frac{\alpha-1}{\alpha}\right)^{1-ia},
\end{align}
which, together with the prefactor $\alpha^{1+ib}(\alpha-1)^{ia-1}$,
leaves only the pure phase $\alpha^{i\nu}$. With
$\frac{i}{\nu(1-i\nu)}\sim\frac{i}{\nu}$ as $\nu\to0$, the leading
resonant behaviour is
\begin{align}
\beta_{\omega\omega'} \simeq \frac{\tau_s}{2\pi}\sqrt{\frac{\omega'}{\omega}}\,
\frac{i}{\nu}\alpha^{i\nu},\qquad \nu=\tau_s(\omega-\omega'),
\end{align}
and hence
\begin{align}\label{sup_res}
|\beta_{\omega\omega'}|^2 \simeq \frac{1}{4\pi^2}\frac{\omega'}{\omega}
\frac{1}{(\omega-\omega')^2}.
\end{align}
This \(\alpha\)-independent inverse-square resonance is a generic superluminal feature.

\subsubsection{High‑frequency tail ($\omega'\gg\omega$, $\omega'\tau_s\gg1$)}

For large $\omega'$, the dominant contribution to the integral in
Eq.~\eqref{super_xinteg} comes from the neighbourhood of
the lower limit $x=\alpha-1$. Expanding the phase to quadratic order
and the prefactor to leading order, the resulting integral is a Fresnel
integral (stationary point at the boundary). Evaluating the
$\varepsilon$ integral over $[0,\infty)$ gives
\begin{align}
|\beta_{\omega\omega'}|^2 \sim \frac{1}{4\pi^2}\,\frac{1}{\omega\,\omega'},\qquad
\omega' \gg \omega,\,1/\tau_s,
\end{align}
independent of $\alpha$. This universal $1/(\omega\omega')$ tail
matches the behaviour found in the subluminal and luminal regimes.

\subsubsection{Relation to the luminal case}
\label{sec:superluminal_limit}

The $\alpha\to1^{+}$ limit is controlled by the large-argument asymptotics
of the hypergeometric function in Eq.~\eqref{super_exact_Eva}.
With $A=1-ia$, $B=2$, $C=2-i\nu$, $z=-1/K$ ($K=\alpha-1\to0^{+}$),
the standard expansion \cite{AbramowitzStegun1965}
\begin{align}
{}_2F_1(A,B;C;z)\sim
\frac{\Gamma(C)\Gamma(B-A)}{\Gamma(B)\Gamma(C-A)}(-z)^{-A}
+ \frac{\Gamma(C)\Gamma(A-B)}{\Gamma(A)\Gamma(C-B)}(-z)^{-B}
\end{align}
yields
\begin{align}
{}_2F_1(1-ia,2;2-i\nu;-1/K)
&\sim
\frac{\Gamma(2-i\nu)\Gamma(1+ia)}{\Gamma(1-i\nu+ia)}\,K^{\,1-ia}
+ O(K^{2}).
\end{align}
Multiplying by the prefactor $\alpha^{1+ib}K^{ia-1}i/[\nu(1-i\nu)]$,
the first term becomes $O(K^{0})$ while the second vanishes as $K^{ia+1}$.
Hence, for fixed $\omega\neq\omega'$ (or equivalently for \(\nu\neq0\)),
\begin{align}\label{Sup_lum_lim}
\beta_{\omega\omega'}
&\xrightarrow{\alpha\to1^{+}}
\frac{\tau_s}{2\pi}\sqrt{\frac{\omega'}{\omega}}\,
\frac{i}{\nu(1-i\nu)}\,
\frac{\Gamma(2-i\nu)\Gamma(1+ia)}{\Gamma(1-ib)}
\;+\;O(K),
\end{align}
where $a\to2\tau_s\omega$, $b\to-\tau_s(\omega+\omega')$, and
$\nu=\tau_s(\omega-\omega')=-\Delta\tau_s$ (so $\Gamma(-i\nu)=\Gamma(i\Delta\tau_s)$).
Using $\Gamma(2-i\nu)=(1-i\nu)(-i\nu)\Gamma(-i\nu)$, we obtain
\begin{align}
\beta_{\omega\omega'}
\xrightarrow{\alpha\to1^{+}}
\frac{\tau_s}{2\pi}\sqrt{\frac{\omega'}{\omega}}\,
\Gamma(i\Delta\tau_s)\,
\frac{\Gamma(1+2i\omega\tau_s)}{\Gamma(1+i\tau_s(\omega+\omega'))}
=
\frac{\tau_s}{2\pi}\sqrt{\frac{\omega'}{\omega}}\,
B\!\bigl(i\Delta\tau_s,\,1+2i\omega\tau_s\bigr),
\end{align}
which is exactly the luminal result Eq.~\eqref{eq:luminal_beta} up to an overall phase.

Therefore as $\alpha\to1^{+}$ the superluminal case connects smoothly to the luminal case;
there is no discontinuity.  Consequently, the modulus squared in the
limit coincides with Eq.~\eqref{ex_beta}, and the $\tau_s$-controlled thermal factor
$1/\sinh(2\pi\omega\tau_s)$ together with the pair-correlation width
$\Delta\omega'\sim1/\tau_s$ are shared continuously across
$\alpha=1$.  The diagonal $\omega=\omega'$ pole
$|\beta|^2\sim(\omega-\omega')^{-2}$ is common to both cases and
requires wave-packet regularisation in the usual way.

Notably, while $\beta$ is continuous across $\alpha=1$, the local surface
gravity $\kappa = (\alpha-1)/(2\alpha\tau_s)$ (Eq.~\ref{Eq:KapSup}) vanishes
as $\alpha\to1^+$, whereas the luminal case has $\kappa=1/(2\tau_s)$.
This discontinuity shows that the scattering coefficients are insensitive
to the magnitude of $\kappa$, depending instead on the functional form of
the horizon — a point developed in the following subsection.

\subsubsection{Non-thermality}

Near the horizon, we expand the trajectory as
\begin{align}
p(u) = p_h - A\,(u_h-u)^{1/2} + O(u_h-u), \qquad
A = 2\sqrt{\frac{2v\tau_s\alpha}{\alpha-1}},
\end{align}
characteristic of a Cauchy horizon with a square-root singularity.  We relate the coefficient $A$ to the local surface gravity $\kappa_\text{loc}$, defined in Eq.~\ref{Eq:KapSup}, through $A = 2\sqrt{v/\kappa_\text{loc}}$, with $\kappa_\text{loc} = (\alpha-1)/(2\alpha\tau_s)$ and hence the Hawking temperature $T_H = \hbar\kappa/(2\pi k_B) = \hbar(\alpha-1)/(4\pi\alpha k_B\tau_s)$.  The local surface gravity $\kappa_\text{loc} = (\alpha-1)/(2\alpha\tau_s)$ approaches $1/(2\tau_s)$ for $\alpha \gg 1$, the same value as the luminal case. Despite this numerical coincidence, the exact Bogoliubov coefficient (Eq.~\eqref{super_exact_Eva}) yields a non‑thermal spectrum for all $\alpha > 1$. Hence a finite surface gravity alone is insufficient to guarantee thermality; the global trajectory structure (here a Cauchy-horizon square-root singularity) controls the spectrum.

\subsection{Summary}

The three regimes reveal a rich structure at the critical trajectory
$\alpha=1$, with both sides converging to the same luminal Beta
function.

For $\alpha<1$ no horizon forms.  The exact Bogoliubov coefficient
(Eq.~\eqref{eq:beta_exact}) is a combination of Gamma functions, giving a
non-thermal spectrum with exponential high-frequency suppression
$e^{-2\pi\tau_s(1-\alpha)\omega'}$ (Eq.~\eqref{eq:exact_highfreq}) and
infrared-finite behaviour $|\beta|^2\propto\omega'$
(Eq.~\eqref{EQ:lowfreq_ex}).  As $\alpha\to1^-$ the coefficient reduces to
the luminal Beta function (Eq.~\eqref{eq:beta_luminal_limit}), so the
approach to the horizon-forming case is continuous.

At $\alpha=1$ the exact $\beta_{\omega\omega'}$ is a Beta function
(Eq.~\eqref{eq:luminal_beta}).  Its modulus squared (Eq.~\eqref{ex_beta})
is not itself a Planck spectrum: it is a kernel, not a per-mode occupation
number.  It factorises, however, into a density-of-states factor and a sum
of three terms (Eq.~\eqref{eq:decomp}), one carrying the Planck weight
$N_\omega=1/(e^{4\pi\omega\tau_s}-1)$ at $T=\kappa/2\pi=1/(4\pi\tau_s)$ and
another the Bose factor $n(\Delta)=1/(e^{2\pi\Delta\tau_s}-1)$ of the
detuning.  The thermal weights are therefore exact, not artefacts of the
near-horizon approximation, and the pair correlation has width
$\Delta\omega'\sim1/\tau_s$.  The raw mode sum nevertheless diverges at
both ends: logarithmically in the ultraviolet, from the branch point where
the mirror becomes luminal, and as a double pole at $\omega'=\omega$, where
the density of states and the Bose factor are simultaneously singular at
exact degeneracy.  The per-mode Planck distribution
$N_\omega=1/(e^{4\pi\omega\tau_s}-1)$ emerges after diagonalising the
right- and left-moving sectors \cite{CarlitzWilley1987}.

For $\alpha>1$ a local horizon forms at a finite retarded time, with a
square-root singularity in the null-coordinate map.  The exact
$\beta_{\omega\omega'}$ (Eq.~\eqref{super_exact_Eva}) develops a resonant
pole at $\omega=\omega'$ whose coefficient is independent of $\alpha$
(Eq.~\eqref{sup_res}).  Away from resonance the spectrum is non-thermal with
power-law tails.  As $\alpha\to1^+$ the coefficient connects smoothly to the
same luminal Beta function (Sec.~\ref{sec:superluminal_limit}), so the
$\tau_s$-controlled thermal factor and the pair-correlation width are shared
continuously across $\alpha=1$.

Thus $\alpha=1$ acts as an attracting point in the space of Bogoliubov
spectra: both branches converge to the same luminal Beta function.  The
attraction is spectral rather than geometric.  The local surface gravity and
the causal structure remain discontinuous across $\alpha=1$, which shows
that the spectrum is governed by the global trajectory and not by $\kappa$
alone.  The two sides differ qualitatively, in causal structure (no horizon
versus local horizon) and in spectral shape (exponential suppression versus
resonant power-law tails), and these differences supply the observable
signatures discussed in Sec.~\ref{sec:experimental}.

\section{Experimental Realization and Predicted Signatures}
\label{sec:experimental}

In this section we consider the luminal case, $\alpha=v_f/v=1$, in which
the final speed of the profile Eq.~\eqref{Eq:reg_vel} equals the wave speed
$v$.  The subluminal regime ($\alpha<1$) produces no horizon; its spectrum
is infrared-finite ($|\beta|^2\propto\omega'$) with an exponential cutoff
above $\omega'\sim1/[2\pi(1-\alpha)\tau_s]$, yielding a finite total pair
number.  The superluminal regime ($\alpha>1$) forms a local horizon but is
not realisable in the CPW platform described below.  The luminal case is
therefore the only one in which the thermal prediction can be tested, and it
serves as an attracting point in the space of spectra: both the subluminal
and superluminal branches converge to the same luminal Beta function as
$\alpha\to1$.

\subsubsection{Measurement Platform and Constraints}

We realise the moving mirror by terminating a superconducting coplanar waveguide (CPW) with a DC‑SQUID whose flux bias $\Phi(t)$ modulates the effective inductance, as discussed in Sec.~\ref{sec:framework}. In the long‑wavelength limit $\omega L(t)/v \ll 1$, the reflection coefficient reduces to $R(\omega,t) = e^{2i\omega L(t)/v}$ (up to an irrelevant sign), corresponding to a Dirichlet boundary at $x = L(t)\equiv L_{\rm eff}$. 
The effective mirror position is \cite{Johansson2009, johansson_2010, Wilson2011}
\begin{align}
L(t) \equiv\frac{L_J(\Phi(t))}{L_0}, \qquad
L_J(\Phi) = \frac{(\Phi_0/2\pi)^2}{E_J(\Phi)}, \qquad
E_J(\Phi) = 2E_{J0}\left|\cos\frac{\pi\Phi}{\Phi_0}\right|, 
\end{align}
where $L_J$ is the linearized Josephson inductance, $L_0$ the CPW inductance per unit length, $\Phi_0 = h/(2e)$ the flux quantum,  $E_J(\Phi)$ the flux-dependent Josephson energy of a symmetric DC SQUID and \(E_{J0}\) is the maximum Josephson energy of a single junction (at zero phase difference). 
Since $|\cos\frac{\pi\Phi}{\Phi_0}|\le 1$, the smallest possible $L_J$ occurs at $\Phi=0$:
\begin{align}
L_J^{\min}=\frac{(\Phi_0/2\pi)^2}{2E_{J0}},\qquad 
L_{\min}\equiv \frac{L_J^{\min}}{L_0}=\frac{(\Phi_0/2\pi)^2}{2L_0E_{J0}}>0 .
\end{align}
Hence the effective mirror position simplifies to
\begin{align}\label{EQ:INDFLUXRela}
L(t) = \frac{L_{\min}}{|\cos(\pi\Phi(t)/\Phi_0)|},
\end{align}
so that $L(t)\ge L_{\min}>0$ always.
The minimum effective length $L_{\min}$ coincides with the asymptotic offset used in the trajectory profile of Sec.~\ref{sec:framework}. 

Collecting the Fermi-Dirac profile trajectory from Eq.~\eqref{re_traje} and inverting the inductance–flux relation in Eq.~\eqref{EQ:INDFLUXRela} yields the required flux waveform,
\begin{equation}
\Phi(t) = \frac{\Phi_0}{\pi} \arccos\!\left(\frac{L_{\min}}{L(t)}\right),\qquad
L(t) = v t + v\tau_s \ln(1+e^{-t/\tau_s}) + L_{\min},
\end{equation}
where the final speed equals the phase velocity $v$ (luminal case). Since $L(t) \ge L_{\min}$ and the trajectory is monotonic, the inversion $\Phi(t) = (\Phi_0/\pi)\arccos(L_{\min}/L(t))$ uses the principal branch and is single‑valued.
As $\Phi\to\Phi_0/2$, the SQUID inductance diverges and the Josephson energy vanishes, breaking the boundary condition. This sets a maximum length
$L_{\max} = L_{\min}/|\cos(\pi\Phi_{\max}/\Phi_0)|\equiv rL_{\min}$ ($r>1$) corresponding to a flux $\Phi_{\max}=(\Phi_0/\pi)\arccos(1/r)$. Consequently, the mirror trajectory is bounded by the maximum flux that can be applied before the SQUID leaves its superconducting operating regime.

Two physical constraints then fix the feasible range of $\tau_s$.  First the Dirichlet condition requires
$\omega L/v\ll1$ at the frequencies carrying the signal. Taking
$\omega\sim\kappa$ with $\kappa=1/(2\tau_s)$ and $L\le L_{\max}=rL_{\min}$ gives
\begin{equation}
\tau_s \gtrsim \frac{L_{\max}}{2v}=\frac{r L_{\min}}{2v},
\label{diri_c}
\end{equation}
an order-unity condition rather than an asymptotic one.  The relative phase
error is $(\omega L/v)^2/3$: at $\omega=\kappa$ it is $2.8\%$ at $L_{\min}$
and $19\%$ at $L_{\max}$, while at the $1\;\text{GHz}$ peak it stays below
$2\%$ along the whole trajectory.  Second, the ramp must last long enough
for the mirror to approach its asymptotic speed.  The useful displacement is
$L_{\max}-L_{\min}=(r-1)L_{\min}$, giving a ramp time
$\Delta t\approx(r-1)L_{\min}/v$, and for the linear regime to dominate
\begin{equation}
\tau_s \lesssim \frac{L_{\max}-L_{\min}}{v}=\frac{(r-1)L_{\min}}{v}.
\label{ramp_bd}
\end{equation}
Equations~\eqref{diri_c} and~\eqref{ramp_bd} admit a solution only for
$r>2$, and the admissible interval
\begin{equation}
\frac{r}{2}\,\frac{L_{\min}}{v} \lesssim \tau_s
\lesssim (r-1)\,\frac{L_{\min}}{v}
\end{equation}
is narrow by construction, its endpoints differing by $2(r-1)/r<2$ for
every $r$, so no choice of geometry yields a wide margin.  Choosing $r=3$
and taking $L_{\min}=1.2\;\text{mm}$, $v=10^8\;\text{m/s}$ gives
\begin{equation}
18\;\text{ps} \lesssim \tau_s \lesssim 24\;\text{ps},
\end{equation}
and we select $\tau_s=20\;\text{ps}$.  The evaluated ratios are
$\kappa L_{\min}/v\simeq0.30$ and $\kappa L_{\max}/v\simeq0.90$, so the
long-wavelength treatment is accurate where the signal is concentrated and
degrades by a factor of order unity at the top of the band and the far end
of the trajectory.  The plasma frequency of the SQUID,
$\omega_p/2\pi\sim10\;\text{GHz}$, imposes the floor
$\tau_s\gtrsim1/\omega_p\simeq16\;\text{ps}$, which is satisfied and which
prevents lowering $L_{\min}$ enough to relax either ratio appreciably.  The
resulting horizon temperature is
\begin{equation}
T_H=\frac{\hbar}{4\pi k_B\tau_s}\approx30\;\text{mK},
\end{equation}
with characteristic frequency
$\kappa/2\pi=1/(4\pi\tau_s)\approx4\;\text{GHz}$.  The mirror spends
$\delta t\approx(r-1)L_{\min}/v-rL_{\min}/(2v)\approx6\;\text{ps}$ in the
near-linear regime.

The consistency window $r>2$ is equivalent to 
$\Phi_{\max}>\Phi_0/3$ [since 
$r=1/|\cos(\pi\Phi_{\max}/\Phi_0)|$]. 
The absolute SQUID ceiling is $\Phi_0/2$ 
(i.e.\ $E_J\to0$, $L_{\mathrm{eff}}\to\infty$); with our choice 
$r=3$ ($\Phi_{\max}\approx0.39\,\Phi_0$) this places the operating point 
in the intermediate regime $\Phi_0/3<\Phi_{\max}<\Phi_0/2$.

\subsubsection{Measurement Procedure}

The output field from the CPW carries the mirror-induced signal superimposed on the zero-point and thermal background. The standard output of a phase-insensitive (symmetrized) detector measuring a single bosonic channel is the symmetrized energy spectral density \cite{Clerk:2008tlb}. For an input field at temperature $T_0$ this takes the form
\begin{equation}
S(\omega)=\hbar\omega\coth\!\left(\frac{\hbar\omega}{2k_BT_0}\right)
+2\hbar\omega N_\omega ,
\end{equation}
where the first term is the symmetrized noise of a thermal state at bath temperature $T_0$ (vacuum plus thermal contributions combined), and the second term is the excess noise produced by the moving mirror---the Hawking/DCE signal. The factor of 2 in $2\hbar\omega N_\omega$ reflects that such a detector simultaneously measures both field quadratures---the two orthogonal amplitude components of the mode---via $X=(a+a^\dagger)/\sqrt{2}$ and $Y=(a-a^\dagger)/(i\sqrt{2})$; their sum $X^2+Y^2 = 2a^\dagger a + 1$ gives an excess over vacuum of $2N_\omega$. In the quantum limit $k_BT_0 \ll \hbar\omega$, the vacuum-subtracted excess spectral density simplifies to
\begin{equation}
S_{\text{excess}}(\omega) \approx 2\hbar\omega\,N_\omega.
\label{eq:excess_power}
\end{equation}

For the luminal trajectory the exact Bogoliubov kernel already contains the
Planck weight with the correct Bose factors, Eq.~\eqref{eq:decomp}:
$|\beta_{\omega\omega'}|^2$ separates, for $\omega'>\omega$, into a vacuum
term, a term proportional to $N_\omega=1/(e^{4\pi\omega\tau_s}-1)$, and a
detuning factor $n(\Delta)$.  Hence the thermal scale
$T=\kappa/2\pi=1/(4\pi\tau_s)$ is exact, not an artefact of the
near-horizon approximation.  After the usual right/left-sector
diagonalisation \cite{CarlitzWilley1987} this gives the per-mode occupation
\begin{equation}
N_\omega = \frac{1}{e^{2\pi\omega/\kappa}-1},\qquad \kappa=\frac{1}{2\tau_s}.
\label{eq:thermal_Nomega}
\end{equation}
The power spectrum $\omega N_\omega$ peaks where $x/(e^x-1)$ is maximal,
$x=2\pi\omega/\kappa\simeq1.594$, that is at $\omega\simeq0.254\kappa$ or
$f\simeq1.0\;\text{GHz}$, where $N_\omega\simeq0.26$ and the excess is
$S_{\text{excess}}\simeq0.13\,\hbar\kappa\simeq0.51\,\hbar\omega_{\rm peak}$
per mode.  By $4\;\text{GHz}$ the occupation has fallen to
$N_\omega\simeq0.0019$, an excess of $\sim4\times10^{-3}\,\hbar\kappa$, so
the informative band lies below a few GHz, with the peak near $1\;\text{GHz}$
as the optimal observation window.

Fitting the measured excess spectrum $S_{\text{excess}}(\omega)$ to
Eq.~\eqref{eq:thermal_Nomega}, with $\kappa$ fixed by the known $\tau_s$,
tests the Hawking temperature with no free parameters.  Since the Planck
weight is exact in the kernel, Eq.~\eqref{eq:decomp}, and not merely in
Eq.~\eqref{Eq:near_hori}, the same fit tests the exact trajectory rather
than the near-horizon approximation.  Two features of the exact kernel
sharpen the test.  In the outgoing frequency, and away from the degenerate
channel, the thermal factor
$1/\sinh(2\pi\omega\tau_s)\simeq2e^{-2\pi\omega\tau_s}$ suppresses the
spectrum above $\omega\sim\kappa/2\pi=1/(4\pi\tau_s)\simeq4\;\text{GHz}$;
this is the kernel's own cutoff, shallower than the $e^{-4\pi\omega\tau_s}$
falloff of the occupation, and it follows from the exact trajectory rather
than from Eq.~\eqref{Eq:near_hori}.  In the incoming frequency the kernel
retains the power tail $|\beta|^2\propto1/\omega'$ for $\omega'\gg\omega$,
inherited from the branch point at $u\to0^-$.  The finite duration of the
ramp enters only above $\omega\sim1/\delta t\simeq25\;\text{GHz}$ with
$\delta t\simeq6\;\text{ps}$, so throughout the band where the signal sits
the idealised form applies and the departures to be measured are those of
the exact kernel, not of the ramp.

Beyond the single-mode power spectrum, the paired nature of the emission is
encoded in the two-mode kernel $\beta_{\omega\omega'}$.  Photons are emitted
as time-correlated pairs during the ramp, and this pairing appears as a
non-zero two-mode correlator $S_\times(\omega,\omega')\propto
\beta_{\omega\omega'}$ that cannot arise from uncorrelated thermal or
classical noise.  At fixed $\omega$ the correlation decays as $1/\omega'$
for $\omega'\gg\omega$, the branch-point tail of Eq.~\eqref{ex_beta}.  That
tail is also present in the near-horizon kernel Eq.~\eqref{Eq:near_hori}, so
it confirms the horizon rather than discriminating between the exact and
idealised trajectories.  The discriminating feature lies at the other end:
the near-horizon kernel diverges as $1/\omega'$ as $\omega'\to0$, whereas
the exact kernel vanishes as $\omega'$, because the linear term in $p(u)$
restores the inertial past.  Measuring the infrared slope of
$S_\times(\omega,\omega')$ therefore tests the trajectory itself, not merely
the existence of a horizon.  The double pole of the exact kernel sits at
$\omega'=\omega$ and is integrable against the finite resolution
$\Delta\omega_{\rm res}\sim1/\delta t$ of any measurement, contributing a
finite rate rather than an unbounded count; the pairing signal is extracted
at $\omega'\neq\omega$, where the kernel is smooth.  Cross-correlation of
output modes was demonstrated in the DCE experiments of
\cite{johansson_2010,Wilson2011}.

\section{Conclusion}
\label{sec:conclusion}

We have presented a complete analytic solution for a moving mirror with
a Fermi--Dirac velocity profile in three regimes---subluminal
($\alpha<1$), luminal ($\alpha=1$), and superluminal
($\alpha>1$)---motivated by its realisation in a SQUID-terminated
coplanar waveguide.  The exact Bogoliubov coefficients take closed
forms in each case: for subluminal, a combination of Gamma functions;
for luminal, an Euler Beta function; and for superluminal, a Gauss
hypergeometric function.  The point $\alpha=1$ acts as an attracting
limit in the space of Bogoliubov spectra: both the subluminal and
superluminal branches converge smoothly to the same luminal Beta
function as $\alpha\to1^\mp$, sharing the $\tau_s$-controlled thermal
factor and pair-correlation width.  The attraction is spectral rather
than geometric---the local surface gravity and causal structure remain
discontinuous across $\alpha=1$, underscoring that the spectrum is
governed by the global trajectory, not by $\kappa$ alone. 
 In the
luminal case, we recover the  Carlitz--Willey kernel
$
|\beta_{\omega\omega'}^{(0)}|^2 =
\frac{1}{2\pi\kappa\,\omega'}\frac{1}{e^{2\pi\omega/\kappa}-1}
$
with surface gravity $\kappa=1/(2\tau_s)$ in
the near-horizon limit---defined by
$|u|\ll\tau_s$ and $2\tau_s\ln(\tau_s/|u|)\gg|u|$, where
$u=t-x/v$ is the retarded time.

On the experimental side, we have focused on the luminal case, $\alpha=1$,
together with the $\alpha\to1^-$ limit of the exact subluminal result,
showing that the required flux waveform is realisable within the constraints
imposed by the SQUID plasma frequency and the finite dynamic range of the
flux bias.  The luminal condition $r=L_{\max}/L_{\min}>2$ (with
$L_{\min},L_{\max}$ the extremal values of the tunable inductance in the
operating window) forces operation in the regime
$\Phi_0/3<\Phi_{\max}<\Phi_0/2$, where the available displacement is large
enough to accommodate the luminal ramp.  For the benchmark parameters
$L_{\min}=1.2$ mm, $r=3$, and $\tau_s=20$ ps, the ramp-duration and
plasma-frequency constraints are satisfied, and the Dirichlet condition,
marginal at the far end of the trajectory ($\kappa L_{\max}/v\simeq0.9$),
remains accurate to a few percent across the thermal band, yielding a
horizon temperature $T_H\approx30$ mK and a characteristic frequency
$\kappa/2\pi\approx4$ GHz.  The finite ramp duration
$\Delta t=(r-1)L_{\min}/v\simeq24$ ps corresponds to
$1/\Delta t\simeq40$ GHz, far above the thermal band, so truncating the
trajectory there leaves the observed frequencies unaffected and the thermal
peak at $\omega\simeq0.25\kappa$, that is $f\simeq1$ GHz, remains
distinguishable.  Both effects are quantitatively understood and do not
obscure the main signatures.

The convergence of both branches to the same luminal fixed point is a
robust kinematic prediction that highlights the universality of the
Beta-function spectrum.  In the superconducting circuit implementation,
the $\alpha\to1^-$ limit of the exact subluminal result already
provides a direct probe of the underlying horizon physics, with the
experimental signatures discussed in
Sec.~\ref{sec:experimental} offering a clear test of the predicted
thermal spectrum.

\section*{Acknowledgments}

We thank Jorma Louko for helpful discussions, and also acknowledge useful conversations with Wan Mohamad Husni Wan Mokhtar.

\end{document}